\documentclass[aps,prl,reprint,floatfix,amsmath,amssymb,superscriptaddress,nolongbibliography]{revtex4-2}
\usepackage[T1]{fontenc}
\usepackage{graphicx,booktabs,bm,microtype}
\usepackage[colorlinks=true,linkcolor=blue,citecolor=blue,urlcolor=blue]{hyperref}

\newcommand{\Th}{\mathrm{Th}}
\newcommand{\CaF}{\mathrm{CaF}_2}
\newcommand{\ThCaF}{^{229}\mathrm{Th}{:}\mathrm{CaF}_2}
\newcommand{\drsq}{\delta\langle r^2\rangle}
\newcommand{\rsq}{\langle r^2\rangle}
\newcommand{\fmsq}{\mathrm{fm}^2}
\newcommand{\GHzfm}{\mathrm{GHz}/\mathrm{fm}^2}
\newcommand{\MHz}{\mathrm{MHz}}

\newcommand{\kHz}{\mathrm{kHz}}
\newcommand{\angstrom}{\text{\AA}}

\newcommand{\DF}{\Delta F}
\newcommand{\Thfour}{\mathrm{Th}^{4+}}
\newcommand{\Ththree}{\mathrm{Th}^{3+}}
\graphicspath{{figures/}{./}}

\newcommand{\LetterTitle}{Positive Field Shift Linking Solid-State and Trapped-Ion\texorpdfstring{\\}{ }\texorpdfstring{$^{229}\mathrm{Th}$}{229Th} Nuclear Clocks}

\begin{document}
\title{\LetterTitle}
\author{Han Wang}
\author{Zheng Pan}
\author{Rundong Zhao}
\email{rdzhao@buaa.edu.cn}
\affiliation{School of Physics, Beihang University, Beijing 100191, China}
\date{\today}

\begin{abstract}
Guiding trapped-ion $^{229}\Th$ searches from solid-state clock measurements requires knowing whether the host crystal shifts the nuclear resonance up or down. Using relativistic all-electron many-body calculations including QED effects, we show that $\CaF$ induces a positive shift of $+148(20)\,\MHz$ at its $C_{3v}$ site relative to free $\Thfour$. Pauli orthogonalization of fluoride tails outweighs $\Thfour$ core screening, placing trapped $\Thfour$ at $2\,020\,407\,241(20)\,\MHz$ and $\Ththree$ at $2\,020\,406\,670(100)\,\MHz$, over $400\,\MHz$ below current experimental search targets.
\end{abstract}
\maketitle

The $8.4\,\mathrm{eV}$ isomeric transition of $^{229}\Th$ is the only nuclear transition accessible to tabletop lasers and forms the basis of the nuclear clock~\cite{PeikTamm2003,Colloquium2026}. It has been driven resonantly in doped crystals and thin films~\cite{Tiedau2024,Elwell2024,zhangfilm2024}, referenced to an optical clock with kilohertz precision in $\ThCaF$~\cite{Zhang2024}, and reproduced across samples, temperatures, and laboratories~\cite{Higgins2025,Ooi2026,Morawetz2026,Pimon2026,Hiraki2026}. While a solid offers a macroscopic number of nuclei, its crystal fields shift and broaden the line; the highest accuracy is therefore expected from isolated $\Thfour$ and $\Ththree$ ions in traps~\cite{PeikTamm2003,Campbell2012}, where laser excitation has not yet been achieved. As narrow-band laser scanning across $100\,\MHz$ with few trapped ions takes weeks~\cite{WangTrap2026}, connecting the solid-state frequency reference to trapped-ion searches hinges on both the sign and the magnitude of the host-induced nuclear field (isomer) shift.

Since the nuclear charge radius increases upon isomer excitation~\cite{Thielking2018,Safronova2018}, the sign of this crystal--ion offset depends on whether embedding closed-shell $\Thfour$ in an ionic lattice raises or lowers the relativistic electron contact density inside the nucleus---a parts-per-million change atop the ionic core. Previously, mapping sphere-projected valence populations onto diffuse atomic orbitals predicted a negative host shift ($-264\,\MHz$) dominated by $d$- and $f$-shell screening~\cite{Perera2025}. In the crystal, however, two large short-range effects compete: Pauli orthogonalization to the occupied $\Thfour$ shells forces penetrating fluoride tails to acquire compact, core-like oscillations that raise the electron density within the Th nucleus, whereas outward relaxation of the $\Thfour$ shells screens and lowers it.

Here, we determine the crystal--ion field shift directly from relativistic all-electron energy derivatives with respect to the nuclear charge radius, combining periodic four-component calculations with embedded-cluster coupled-cluster theory, spin-orbit coupling, and newly implemented first-order quantum-electrodynamic (QED) and Breit corrections. We find that, relative to free $\Thfour$, the host shift at the polar $C_{3v}$ center in $\ThCaF$ is positive, $\DF = +14.1(8)\,\GHzfm$, placing the crystal centroid $148(20)\,\MHz$ \emph{above} free $\Thfour$. This shifts the predicted trapped-ion clock frequencies to $2\,020\,407\,241(20)\,\MHz$ for $\Thfour$ and $2\,020\,406\,670(100)\,\MHz$ for $\Ththree$, more than $400\,\MHz$ below currently adopted search targets. Density-matrix projection reveals that Pauli overlap outweighs $\Thfour$ core screening, while nonlocal exchange cuts that screening in half beyond semilocal density-functional theory (DFT). We also show how the first frequency measurement in trapped $\Ththree$ halves the nuclear-radius uncertainty governing fine-structure-constant searches, and outline a single-crystal Stark test accessible before trapped-ion excitation is achieved.

\emph{Relativistic ion-to-crystal field shift.}---Let $q = \rsq$ denote the nuclear mean-square charge radius and $E_X(q)$ the electronic energy in environment $X$. Expanding $E_X(q)$ in the ground-to-isomer radius change $\delta q = 0.0105(13)\,\fmsq > 0$~\cite{Thielking2018,Safronova2018}, the bare nuclear transition energy cancels identically between the crystal ($c$) and free $\Thfour$ ($4$):
\begin{equation}
  \nu_c - \nu_4 = \DF\,\delta q,\quad \DF \equiv F_c - F_4,\quad F_X = \frac{1}{h}\frac{\partial E_X}{\partial q},
  \label{eq:link}
\end{equation}
where $h$ is Planck's constant. Higher relativistic electron density inside the nuclear volume yields $\DF > 0$ and shifts the crystal line above free $\Thfour$. Extracting $\DF$ directly is numerically demanding: for bare $\Thfour$, the inner $s_{1/2}$ and $p_{1/2}$ shells generate a huge background $F_4 = 2.080\times 10^6\,\GHzfm$, so resolving a $100\,\MHz$ host offset ($\sim 10\,\GHzfm$) requires $F_X$ to $5$ parts per million.

\begin{figure*}[t!]
  \centering
  \includegraphics[width=0.95\textwidth]{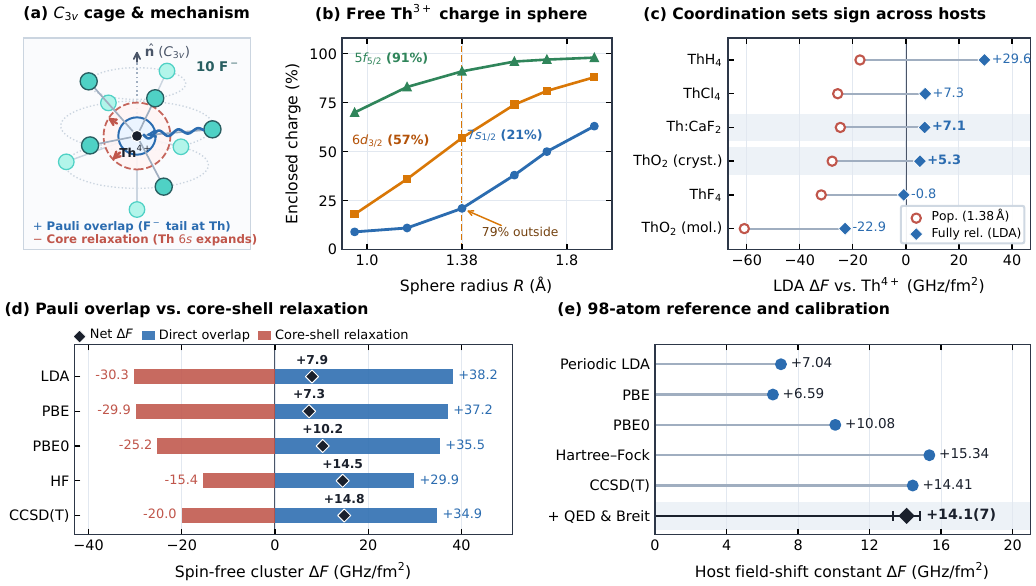}
  \caption{Microscopic mechanism and many-body corrections of the positive host field shift. (a)~Local ten-fluoride $C_{3v}$ cage in $\ThCaF$ illustrating the competing mechanisms: Pauli orthogonalization of penetrating $\mathrm{F}^-$ tails raises nuclear contact density ($+$), whereas outward Th $6s$ relaxation lowers it ($-$). (b)~Enclosed charge of free-$\Ththree$ valence orbitals inside radius $R$; at $R = 1.38\,\angstrom$, $79\%$ of $7s_{1/2}$ lies outside. (c)~Fully relativistic LDA shifts versus sphere-population estimates ($R = 1.38\,\angstrom$) across Th compounds and solid-state hosts (shaded). (d)~Spin-free cluster decomposition of $\DF$ into direct overlap ($Q\Delta D Q$), core-shell relaxation, and net shift (diamonds). (e)~Host shift $\DF$ built on the $98$-atom periodic LDA reference via spin-orbit-coupled cluster corrections; the diamond includes QED, Breit, and total uncertainty.}
  \label{fig:mech}
\end{figure*}

To achieve clean cancellation of this core background, we evaluate $F_c$ and $F_4$ on an equal footing by differentiating periodic all-electron quasi-four-component Dirac--Kohn--Sham total energies~\cite{Zhao2021Q4C,Wang2026JPCL} with respect to the Gaussian nuclear charge radius~\cite{VisscherDyall1997}. Using identical Th basis sets (augmented with atomic nuclear-size orbital responses) and intranuclear integration grids for both the crystal and the free ion ensures that numerical errors in the core cancel~\cite{SuppMat}. This approach reproduces full four-component Dirac--Coulomb energy derivatives for six thorium molecules within $0.33\,\GHzfm$ and atomic many-body $\Ththree$ valence shifts within $6\,\GHzfm$~\cite{SuppMat}. We anchor our solid-state calculation to the dominant reorienting defect in $\ThCaF$: the polar $C_{3v}$ O center formed by $\Thfour$ on a $\mathrm{Ca}^{2+}$ site compensated by two interstitial fluorides [Fig.~\ref{fig:mech}(a)]~\cite{Morawetz2026,WangP2,Pimon2026}. In a $98$-atom supercell within the local-density approximation (LDA), finite-difference total energies at the $\Gamma$ point give $\DF = +7.04\,\GHzfm$ after applying a $\Gamma \to 2\times2\times2$ $k$-point sampling correction~\cite{SuppMat}. Thus, already at the periodic mean-field level, embedding $\Thfour$ in the fluoride lattice raises the electron contact density at the Th nucleus.

\emph{Pauli overlap versus $\Thfour$ shell relaxation.}---To uncover why $\DF > 0$, we partition the periodic density difference $\Delta D = D_c - D_4$ using the projector $P$ onto the occupied $1s$--$6p$ spinors of free $\Thfour$ and its orthogonal complement $Q = 1 - P$~\cite{SuppMat}. Contracting $h^{-1}\partial\hat H/\partial q$ with $Q\Delta D Q$ isolates the direct nuclear penetration of electrons outside the ionic shells, whereas $P\Delta D P + P\Delta D Q + Q\Delta D P$ captures the indirect relaxation of the $\Thfour$ core. In periodic LDA, these two channels nearly cancel: a direct term of $+41.4\,\GHzfm$ (carried by $s_{1/2}$ at $+37.9$ and $p_{1/2}$ at $+3.5\,\GHzfm$, with $+34.3\,\GHzfm$ from the $\mathrm{F}\ 2p$ valence band alone) outweighs an opposing $-34.4\,\GHzfm$ core-shell relaxation, leaving $+7.00\,\GHzfm$~\cite{SuppMat}. Physically, this relaxation does not deplete the $\Thfour$ shells; $99\%$ of it comes from the zero-electron deformation block $P\Delta D Q + Q\Delta D P$~\cite{SuppMat}. Penetrating fluoride density screens the nuclear attraction felt by the outermost closed Th $6s$ shell, causing it to expand radially and pull contact density away from the nucleus [Fig.~\ref{fig:mech}(a)], offsetting most, though not all, of the direct enhancement.

Crucially, this positive direct term requires no ligand-to-metal charge transfer. Forming a single antisymmetrized determinant directly from the frozen occupied orbitals of isolated $\Thfour$ and ten $\mathrm{F}^-$ neighbors in the coordination cage already produces $\DF = +31.3\,\GHzfm$ in Hartree--Fock (HF) theory prior to any orbital relaxation~\cite{SuppMat}. Enforcing Pauli orthogonality against the occupied $\Thfour$ core shells mixes steep, high-curvature Th core $s$-orbital character into the penetrating $\mathrm{F}^-$ tails right near the nucleus, where the attractive nuclear potential is deepest. This directly injects positive contact density through the short-range overlap mechanism well known from M\"ossbauer isomer shifts~\cite{Flygare1965,Simanek1967,Walch1973}.

This short-range overlap origin also highlights a general limitation of mapping sphere-integrated valence populations onto free-ion orbitals. Inside a $1.38\,\angstrom$ sphere around Th, a diffuse free $\Ththree\ 7s_{1/2}$ orbital retains only $21\%$ of its charge, compared with $91\%$ for the much more compact $5f_{5/2}$ orbital [Fig.~\ref{fig:mech}(b)]. Converting the $\mathrm{F}\ 2p$ $s$-wave charge inside that sphere with the atomic $7s$ field-shift constant therefore recovers only $+7.4\,\GHzfm$ of the actual $+31.6\,\GHzfm$ contact shift, while outer $d$ and $f$ tails in regions of weak core potential overcount screening---explaining why standard population models predict a negative shift~\cite{Perera2025}. Renormalizing each partial wave of the $Q$-projected density within a near-nuclear sphere of radius $0.5\,a_0$ ($a_0$ is the Bohr radius) by its enclosed atomic weight restores the positive sign ($+6.2\,\GHzfm$), whereas direct energy differentiation avoids any sphere cutoff altogether~\cite{SuppMat}.

This systematic bias persists across thorium chemistry [Fig.~\ref{fig:mech}(c)], where unnormalized sphere-population estimates undershoot all-electron fully relativistic LDA values by $31$--$47\,\GHzfm$ across halides, hydrides, and oxides. Furthermore, local coordination rather than formal oxidation state or stoichiometry dictates the sign of $\DF$. Eightfold-coordinated fluorite $\mathrm{ThO}_2$~\cite{elwell2025} exhibits a positive shift of $+5.3\,\GHzfm$ in periodic LDA, opposite to population estimates of $-32$ to $-35\,\GHzfm$~\cite{Perera2025,elwell2025}, whereas bent molecular $\mathrm{ThO}_2$ yields $-22.9\,\GHzfm$~\cite{SuppMat}. High-coordination ionic solids pack eight to ten anionic neighbors around $\Thfour$, maximizing short-range Pauli overlap while keeping covalency modest; in contrast, the two short, strongly covalent $\mathrm{Th{=}O}$ bonds ($1.90\,\angstrom$) in molecular $\mathrm{ThO}_2$ transfer substantial density into screening Th $6d$ and $5f$ states, tipping the balance negative.

\emph{Many-body, spin-orbit, and QED corrections.}---Given that core-shell relaxation cancels over $80\%$ of the direct Pauli overlap in LDA, even moderate exchange-correlation errors are strongly amplified in the net residual. We therefore evaluate post-LDA corrections using the exact two-component relativistic Hamiltonian in an embedded $\mathrm{ThF}_{10}^{6-}$ cluster surrounded by $\mathrm{Ca}^{2+}$ core pseudopotentials and Ewald-fitted crystal point charges~\cite{SuppMat}. With spin-orbit coupling included, the embedded cluster reproduces periodic LDA within $0.33\,\GHzfm$ and the periodic PBE-to-LDA~\cite{PBE1996} shift within $0.08\,\GHzfm$, while the same two-component Hamiltonian reproduces the four-component HF-to-LDA shift of molecular $\mathrm{ThF}_4$ within $0.04\,\GHzfm$~\cite{SuppMat}.

\begin{table}[t]
  \caption{Contributions to the host field-shift constant $\DF = F_c - F_4$ and estimated uncertainties ($\GHzfm$). Rows two through five are evaluated in the embedded cluster relative to the $98$-atom periodic LDA reference; totals use unrounded values~\cite{SuppMat}.}
  \label{tab:budget}
  \begin{ruledtabular}
  \begin{tabular}{lrr}
  Contribution & Value & Uncertainty\\
  \colrule
  Periodic LDA & $+7.04$ & $0.14$\\
  HF $-$ LDA, spin-free & $+6.64$ & $0.11$\\
  HF $-$ LDA, spin-orbit part & $+1.66$ & $0.04$\\
  CCSD(T) $-$ HF & $-0.76$ & $0.47$\\
  Spin-orbit $\times$ correlation & $-0.18$ & $0.18$\\
  QED and Breit & $-0.34$ & $0.20$\\
  Geometry and embedding & $0$ & $0.48$\\
  \colrule
  Total $\Delta F$ & $+14.07$ & $0.75$\\
  \end{tabular}
  \end{ruledtabular}
\end{table}

Replacing LDA with HF more than doubles the host shift, adding $+8.30\,\GHzfm$ ($+6.64$ spin-free at quadruple zeta plus $+1.66$ from spin-orbit coupling). The spin-free decomposition in Fig.~\ref{fig:mech}(d) exposes the underlying mechanism. Semilocal functionals suffer from delocalization error, which artificially spreads fluoride charge into screening Th $5f$ states while understating short-range exchange between penetrating ligand tails and the Th $6s$ shell. Stepping from LDA through hybrid PBE0 to HF suppresses both artifacts: direct overlap drops modestly ($+38.2$ to $+29.9\,\GHzfm$), whereas core-shell relaxation is cut in half ($-30.3$ to $-15.4\,\GHzfm$)~\cite{SuppMat}. Correlating $106$ electrons with coupled-cluster singles, doubles, and perturbative triples [CCSD(T)]~\cite{Raghavachari1989} confirms the HF picture: although dynamical correlation enhances both channels substantially at the double-zeta level, its direct ($+4.94\,\GHzfm$) and core-relaxation ($-4.61\,\GHzfm$) increments nearly cancel [Fig.~\ref{fig:mech}(d)]; after basis-set extrapolation, this leaves a spin-free correction of only $-0.76(47)\,\GHzfm$ relative to HF~\cite{SuppMat}.

To include post-Coulomb effects, we evaluate first-order vacuum polarization, a variable-nuclear-size model self-energy operator, and retarded Breit exchange directly on relaxed periodic four-component spinors using response-augmented Th basis sets and perturbative ligand-tail purification (summarized in the Supplemental Material~\cite{SuppMat}; full methodological details will be presented separately). These corrections reflect the same two-channel cancellation: rather than scaling proportionally with net $\DF$ at the $-0.96\%$ atomic ratio of $\Thfour$, they act asymmetrically, reducing the positive direct channel while positive Uehling and negative self-energy shifts largely cancel inside core-shell relaxation~\cite{SuppMat}. As a result, the net QED and Breit shift remains consistently negative across thorium compounds and is governed mainly by Breit exchange. In $\ThCaF$, vacuum polarization ($+0.16$), self-energy ($-0.37$), and Breit exchange ($-0.31\,\GHzfm$) sum to $-0.52\,\GHzfm$ in periodic LDA, scaling to $-0.34(20)\,\GHzfm$ ($-3.6\,\MHz$) at the correlated level~\cite{SuppMat}.

Combining all contributions in Table~\ref{tab:budget} yields $\DF = +14.1(7)\,\GHzfm$, with the dominant uncertainties stemming from local Th--F bond lengths, cluster-to-crystal transfer, and quantum-region convergence~\cite{SuppMat}. Every electronic-structure level in Fig.~\ref{fig:mech}(e) yields a robust positive shift, as does an alternative collinear interstitial geometry ($+4.92\,\GHzfm$ in periodic LDA).

\emph{Trapped-ion clock frequencies and experimental outlook.}---Anchoring Eq.~\eqref{eq:link} to the $98\,\mathrm K$ $C_{3v}$ O-center multiplet centroid $\nu_c = 2\,020\,407\,388.789(20)\,\MHz$~\cite{Pimon2026} places the solid-state resonance $148(20)\,\MHz$ above free $\Thfour$. Warming to room temperature shifts this line by only $1.3\,\MHz$~\cite{Morawetz2026,Pimon2026}, and all other resolved $\ThCaF$ sites (including the $^{87}\mathrm{Sr}$-referenced clock site~\cite{Zhang2024}) lie within $4$--$11\,\MHz$~\cite{Morawetz2026,Hiraki2026}, so the choice of solid-state reference is uncritical at current accuracy. We obtain
\begin{align}
  \nu_4 \equiv \nu(\Thfour) &= 2\,020\,407\,241(20)\,\MHz, \label{eq:th4}\\
  \nu_3 \equiv \nu(\Ththree) &= 2\,020\,406\,670(100)\,\MHz. \label{eq:th3}
\end{align}
\begin{figure}[t]
  \centering
  \includegraphics[width=0.95\columnwidth]{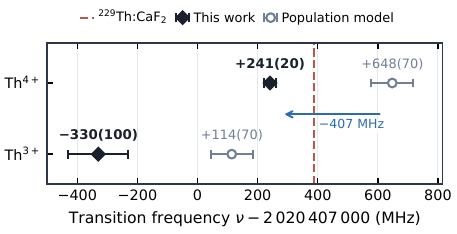}
  \caption{Predicted nuclear clock transition frequencies of trapped $\Thfour$ and $\Ththree$ [Eqs.~\eqref{eq:th4} and~\eqref{eq:th3}] relative to the $98\,\mathrm K$ $\ThCaF$ $C_{3v}$ O-center centroid (dashed line)~\cite{Pimon2026}, compared with population-based estimates~\cite{Perera2025}.}
  \label{fig:freq}
\end{figure}
Closed-shell $\Thfour$ exhibits a single unsplit nuclear line whose $20\,\MHz$ uncertainty combines $8\,\MHz$ from $\DF$ and $18\,\MHz$ from $\delta q$. Equation~\eqref{eq:th3} specifies the $5f_{5/2}$ hyperfine centroid of $\Ththree$ via $F_3 - F_4 = -54.6(42)\,\GHzfm$ from three published atomic many-body calculations~\cite{dzuba2023a,PorsevSafronova2026,Si2025}. Both free-ion transitions lie \emph{below} $\ThCaF$ (Fig.~\ref{fig:freq}), more than $407\,\MHz$ lower than the prevailing population-based search targets~\cite{Perera2025}: a downward revision equivalent to $2$--$4$ months of narrow-band ion-trap scanning~\cite{WangTrap2026}.

Once both ions are excited in traps, the nuclear factor $\delta q$ cancels at first order in the dimensionless ratio
\begin{equation}
  \frac{\nu_c - \nu_4}{\nu_4 - \nu_3} = \frac{\DF}{F_4 - F_3} = 0.26(2),
  \label{eq:ratio}
\end{equation}
offering a clean benchmark of the relativistic solid-state and atomic electronic theory independent of nuclear-structure inputs. Even before $\Thfour$ is driven, measuring $\nu_3$ alone alongside $F_c - F_3 = 68.7(43)\,\GHzfm$ determines $\delta q$ to $6\%$. This halves the $12\%$ nuclear-radius uncertainty that presently dominates the fine-structure-constant sensitivity $K$ of the $^{229}\Th$ clock~\cite{Beeks2025}.

Prior to trapped-ion excitation, the polar $C_{3v}$ defect also offers a single-crystal test of field-induced contact-density shifts. Lacking inversion symmetry, this site responds linearly to a static electric field $\boldsymbol{\mathcal E}$ ($\propto \boldsymbol{\mathcal E}\cdot\hat{\mathbf n}$, along the $C_{3v}$ axis $\hat{\mathbf n}$) by perturbing local Th--F coordination and polarizing the $\Thfour$ core. Embedded-cluster and periodic calculations~\cite{SuppMat} estimate that a $10^7\,\mathrm{V/m}$ field along $[001]$ splits the eight $\langle 111\rangle$ defect orientations into two four-orientation manifolds whose centroids differ on the order of $40\,\kHz$, driven mainly ($\sim 80\%$) by field-induced local lattice relaxation alongside a $\sim 20\%$ clamped-ion electronic contribution. Cooling below $\sim 45\,\mathrm K$ freezes hopping across the $0.13\,\mathrm{eV}$ reorientation barrier~\cite{Pimon2026}, and the weighted combination of the four signed line splittings given in Eq. (S8) cancels the much larger traceless linear quadrupole Stark shifts identically~\cite{Radkevich2026,SuppMat}, isolating the monopole response.

Beyond $\ThCaF$, these results establish that the nuclear contact density of a closed-shell heavy cation in an ionic host is governed by short-range Pauli overlap competing against exchange-sensitive core-shell relaxation, a balance controlled by local coordination across halides and oxides alike. For $^{229}\Th$ nuclear-clock metrology, this positive host shift pinpoints realistic search windows for trapped-ion experiments, turns the first ion excitation into a $6\%$ determination of $\drsq$ that sharpens $\alpha$-variation sensitivity, and motivates an accessible cryogenic single-crystal Stark test beforehand.

\emph{Acknowledgments.}---This work was supported by the National Natural Science Foundation of China (Grant Nos. 52494934 and 12474057) and the Fundamental Research Funds for the Central Universities.

\emph{Data availability.}---The data supporting the findings of this study are available within the article and its Supplemental Material; raw outputs are available from the authors upon reasonable request.

\nocite{Blum2009,Pan2026ASPIRES,vwn,shabaev2004,Sun2020,sun2021dcb,Dyall2007,uehling1935,breit1929,shabaev2013,qedmod2015,yang2026,Fuentealba1985,LiuPeng2009,Kendall1992,pbe0,Kaupp1991,wichmann1956,yerokhin2011,zubova2016,Yamaguchi2024,RaoSmakula1966,Kaiser1962,Porsev2021}
\bibliography{references}
\end{document}